%% file: main.tex
\documentclass[conference]{IEEEtran}
\IEEEoverridecommandlockouts
\usepackage{cite}
\usepackage{amsmath,amssymb,amsfonts}
\usepackage{graphicx}
\usepackage{textcomp}
\usepackage{xcolor}
\usepackage{booktabs}
\usepackage{multirow}
\usepackage{tikz}
\usetikzlibrary{positioning,arrows.meta,calc}

\def\BibTeX{{\rm B\kern-.05em{\sc i\kern-.025em b}\kern-.08em
    T\kern-.1667em\lower.7ex\hbox{\sc e}\kern-.125emX}}

\begin{document}

\title{ZeroSphere: Multi-Evidence Open-Set Recognition for Wi-Fi Intrusion Detection}

\author{
\IEEEauthorblockN{
Yassine Himeur\IEEEauthorrefmark{1},
Adel Oulefki\IEEEauthorrefmark{1},
Shadi Atalla\IEEEauthorrefmark{1},
Mohammad Sami Zitouni\IEEEauthorrefmark{1},
Salem Titouni\IEEEauthorrefmark{2},
Idris Messaoudene\IEEEauthorrefmark{2}\\
and Wathiq Mansoor\IEEEauthorrefmark{3}\\
}
\IEEEauthorblockA{
\IEEEauthorrefmark{1}College of Engineering and Information Technology,
University of Dubai, Dubai, UAE
}
\IEEEauthorblockA{
\IEEEauthorrefmark{2}ETA Laboratory,University Mohamed El Bachir El Ibrahimi
of Bordj Bou Arreridj, 34000, Algeria
}
\IEEEauthorblockA{
\IEEEauthorrefmark{3}School of Computing, Macquarie University, Australia\\
Email: yhimeur@ud.ac.ae
}
}

\maketitle

\begin{abstract}
Machine-learning-based wireless intrusion detection systems (WIDS) achieve near-perfect accuracy on IEEE 802.11 benchmarks under closed-set evaluation, yet unseen attack families remain hard to detect in deployment. We formulate zero-day attack detection in Wi-Fi networks as an open-set recognition problem and introduce a leave-one-attack-family-out protocol on AWID3, withholding each of 13 families in turn, excluding identifiers and received-signal-strength features, and evaluating unseen-family detection under a false-alarm budget. We propose ZeroSphere, which combines (i) a hyperspherical frame encoder trained with synthetic outliers from cross-family mixup; (ii) global prototype-based and local nearest-neighbour novelty scores; and (iii) fusion of these scores with class-balanced random-forest uncertainty, calibrated on known traffic only. Averaged over all families and three seeds, ZeroSphere achieves an AUROC of 0.859 and detects 73.5\% of unseen-attack frames at a 3.8\% false-alarm rate. It reduces FPR95 from 0.658 to 0.300 relative to the random forest and outperforms softmax, energy, Mahalanobis, and deep nearest-neighbour baselines. At a 5\% false-alarm budget, its detection rate matches the random forest's, indicating that its advantage lies in novelty recognition. Including received signal strength raises closed-set macro-F1 from 0.916 to 0.992, while stealthy attacks such as KRACK remain challenging.
\end{abstract}


\input{sec/sec_intro}

\input{sec/sec_related}
\input{sec/sec_method}
\input{sec/sec_setup}
\input{sec/sec_results}

\bibliographystyle{IEEEtran}
\bibliography{refs}

\end{document}

%% file: sec/sec_intro.tex
\section{Introduction}
Enterprise IEEE 802.11 networks remain attractive targets despite advances in wireless security, including WPA3 and IEEE 802.1X authentication. Depending on the security configuration and implementation, threats include management-frame forgery, rogue and evil-twin access points, key-reinstallation attacks, and application-layer attacks originating from the wireless edge~\cite{kolias2016awid,chatzoglou2021awid3}. Machine-learning-based wireless intrusion detection systems (WIDS), trained on labelled datasets such as AWID3~\cite{chatzoglou2021awid3} and its predecessor AWID~\cite{kolias2016awid}, have reported near-perfect accuracy or macro-F1. These approaches range from tree ensembles and deep models~\cite{abdulhammed2018enhancing,vaca2018ensemble,yang2020realtime,bhutta2024lightgbm} to our recent sparse mixture-of-experts detector, which achieves a macro-F1 of 0.996 on AWID3~\cite{titouni2026asmoe}. However, these results are obtained under a \emph{closed-world} assumption: every attack family evaluated at test time is represented during training.

Real deployments can violate this assumption. Attacks exploiting newly discovered vulnerabilities, such as KRACK~\cite{vanhoef2017krack} and Kr00k~\cite{eset2020kr00k}, illustrate the limitations of relying on previously labelled attack examples. Historical evidence also shows that zero-day exploitation can remain undetected for extended periods~\cite{bilge2012zeroday}. A conventional closed-set classifier has no explicit ``none of the above'' output and therefore assigns an unfamiliar attack to a known class, potentially \emph{Normal}. Sommer and Paxson~\cite{sommer2010outside} and, more recently, Arp \emph{et al.}~\cite{arp2022dos} discuss limitations of machine-learning evaluation in security, including restrictive assumptions and spurious data correlations that can prevent strong benchmark performance from translating into operational effectiveness.

This paper formulates Wi-Fi intrusion detection as an \emph{open-set recognition} problem~\cite{scheirer2013openset}: the detector must classify known traffic while identifying potentially unfamiliar inputs. We evaluate this capability by withholding each attack family from training in turn. This protocol provides a controlled proxy for unseen-attack detection, rather than direct evidence of performance against previously undisclosed exploits. We distinguish between recognising a withheld-family frame as unknown and detecting it as malicious through assignment to a known attack class. Our contributions are as follows:
\begin{itemize}
\item \textbf{An unseen-attack evaluation protocol for AWID3:} We evaluate all 13 attack families using a leave-one-attack-family-out protocol, excluding identifiers, absolute timestamps, and RSSI to reduce testbed-specific shortcuts. We distinguish novelty recognition from attack detection under false-alarm budgets calibrated on benign validation traffic.

\item \textbf{ZeroSphere, a multi-evidence open-set WIDS:} A hyperspherical encoder trained with cross-class synthetic outliers provides prototype and nearest-neighbour novelty scores, fused with class-balanced random-forest uncertainty. Score standardisation and threshold selection use only known validation traffic.

\item \textbf{A systematic empirical evaluation:} We compare ZeroSphere with eight baselines spanning anomaly detection, confidence, energy, and distance-based methods. Ablations, per-family results, and RSSI analyses reveal component contributions, trade-offs, and limitations.
\end{itemize}

\input{fig/fig_arch}

%% file: fig/fig_arch.tex
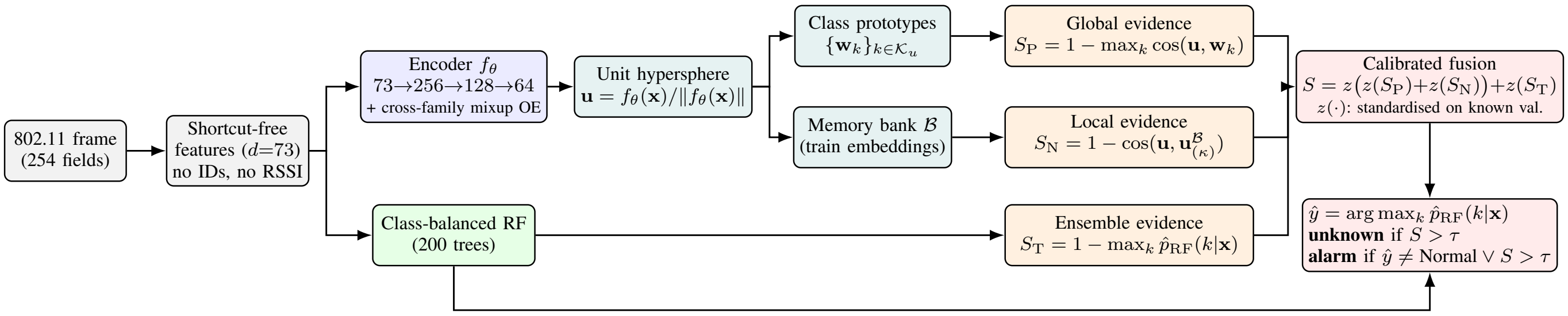
\begin{figure*}[!t]
\centering
\resizebox{0.99\textwidth}{!}{%
\begin{tikzpicture}[
  font=\footnotesize, >=Latex,
  box/.style={draw, rounded corners=3pt, align=center, minimum height=9mm, inner sep=2.5pt, line width=0.6pt},
  data/.style={box, fill=gray!10}, enc/.style={box, fill=blue!8}, head/.style={box, fill=teal!10},
  tree/.style={box, fill=green!10}, score/.style={box, fill=orange!12, text width=35mm, align=center}, dec/.style={box, fill=red!8},
  arr/.style={->, line width=0.7pt}]
\node[data, minimum width=18mm] (raw) at (0,0) {802.11 frame\\(254 fields)};
\node[data, minimum width=21mm] (fe) at (2.55,0) {Shortcut-free\\features ($d{=}73$)\\no IDs, no RSSI};
\node[enc, minimum width=24mm] (mlp) at (5.75,0.95) {Encoder $f_\theta$\\$73{\to}256{\to}128{\to}64$\\{\scriptsize + cross-family mixup OE}};
\node[tree, minimum width=24mm] (rf) at (5.75,-1.25) {Class-balanced RF\\(200 trees)};
\node[head, minimum width=24mm] (sph) at (8.85,0.95) {Unit hypersphere\\$\mathbf{u}=f_\theta(\mathbf{x})/\|f_\theta(\mathbf{x})\|$};
\node[head, minimum width=23mm] (proto) at (11.95,1.7) {Class prototypes\\$\{\mathbf{w}_k\}_{k\in\mathcal{K}_u}$};
\node[head, minimum width=23mm] (bank) at (11.95,0.2) {Memory bank $\mathcal{B}$\\(train embeddings)};
\node[score] (sp) at (15.75,1.7) {Global evidence\\\mbox{$S_{\mathrm{P}}=1-\max_k\cos(\mathbf{u},\mathbf{w}_k)$}};
\node[score] (sn) at (15.75,0.2) {Local evidence\\\mbox{$S_{\mathrm{N}}=1-\cos(\mathbf{u},\mathbf{u}^{\mathcal{B}}_{(\kappa)})$}};
\node[score] (st) at (15.75,-1.25) {Ensemble evidence\\\mbox{$S_{\mathrm{T}}=1-\max_k\hat p_{\mathrm{RF}}(k|\mathbf{x})$}};
\node[dec, minimum width=30mm] (fuse) at (20.2,0.95) {Calibrated fusion\\$S=z\big(z(S_{\mathrm{P}}){+}z(S_{\mathrm{N}})\big){+}z(S_{\mathrm{T}})$\\{\scriptsize $z(\cdot)$: standardised on known val.}};
\node[dec, minimum width=30mm, align=left] (out) at (20.2,-1.25) {$\hat y=\arg\max_k \hat p_{\mathrm{RF}}(k|\mathbf{x})$\\\textbf{unknown} if $S>\tau$\\\textbf{alarm} if $\hat y\neq\text{Normal}\lor S>\tau$};
\draw[arr] (raw)--(fe);
\draw[arr] (fe.east)--++(2.5mm,0)|-(mlp.west);
\draw[arr] (fe.east)--++(2.5mm,0)|-(rf.west);
\draw[arr] (mlp)--(sph);
\draw[arr] (sph.east)--++(2.5mm,0)|-(proto.west);
\draw[arr] (sph.east)--++(2.5mm,0)|-(bank.west);
\draw[arr] (proto)--(sp); \draw[arr] (bank)--(sn);
\draw[arr] (rf.east)--(st.west);
\coordinate (mx) at (18.1,0.95);
\draw[arr] (sp.east)-|(mx)--(fuse.west);
\draw[line width=0.7pt] (sn.east)-|(mx);
\draw[line width=0.7pt] (st.east)-|(mx);
\draw[arr] (fuse)--(out);
\draw[arr] (rf.south)--++(0,-6.5mm)-|(out.south);
\end{tikzpicture}}
\caption{Overview of ZeroSphere. A hyperspherical encoder, trained with synthetic zero-day exposure (cross-family mixup), provides a global (prototype) and a local (nearest-neighbour) novelty evidence, and a class-balanced random forest provides an ensemble evidence and the closed-set label. The evidences are standardised on known validation traffic only and fused into one zero-day score.}
\label{fig:arch}
\end{figure*}

%% file: sec/sec_related.tex
\section{Related Work}
\textbf{Wi-Fi intrusion detection:} AWID~\cite{kolias2016awid} and its successor AWID3~\cite{chatzoglou2021awid3} are widely used benchmarks for IEEE 802.11 wireless intrusion detection. Supervised approaches evaluated on these datasets include reduced-attribute tree models~\cite{abdulhammed2018enhancing}, ensembles~\cite{vaca2018ensemble,bhutta2024lightgbm}, deep networks~\cite{yang2020realtime}, and attack-specialised mixtures of experts~\cite{titouni2026asmoe}. These studies primarily adopt closed-set evaluation, in which the attack families encountered during testing are represented during training. Anomaly detectors such as Kitsune~\cite{mirsky2018kitsune} and isolation forests~\cite{liu2008iforest} can instead learn a reference model of benign traffic and flag deviations. However, they do not inherently assign attack-family labels, and heterogeneous benign traffic can increase false alarms. Evaluation using withheld attack classes has also been explored for network-flow datasets~\cite{sarhan2023zeroday}. Our work examines this setting at the IEEE 802.11 frame level through a systematic leave-one-attack-family-out evaluation on AWID3, distinguishing novelty recognition from attack detection.

\textbf{Open-set recognition and OOD detection:} Scheirer \emph{et al.}~\cite{scheirer2013openset} formalised open-set risk, and OpenMax~\cite{bendale2016openmax} extended open-set recognition to deep networks. Common post-hoc approaches derive novelty scores from trained models using maximum softmax probability (MSP)~\cite{hendrycks2017msp}, energy~\cite{liu2020energy}, class-conditional Mahalanobis distance~\cite{lee2018mahalanobis}, or deep nearest neighbours~\cite{sun2022knn}. Vaze \emph{et al.}~\cite{vaze2022openset} demonstrated that a strong closed-set classifier can provide a competitive open-set baseline. Hyperspherical embeddings~\cite{wang2017normface,wang2018cosface,wang2020hypersphere} normalise representations and support bounded distance measures, while outlier exposure~\cite{hendrycks2019oe} uses auxiliary outliers to encourage low confidence on unfamiliar inputs. ReLU networks can nevertheless produce highly confident predictions far from their training data~\cite{hein2019relu}. Deep ensembles offer a complementary approach to predictive uncertainty estimation~\cite{lakshminarayanan2017ensembles}. Motivated by these findings, ZeroSphere combines geometric novelty scores from a hyperspherical encoder with a confidence-based score from a random forest, drawing on two model families with different inductive biases.

%% file: sec/sec_method.tex
\section{Problem Formulation and Zero-Day Protocol}
\label{sec:problem}
Let $\mathcal{Y}=\{0,1,\dots,C\}$ denote the label space, where $0$ denotes \emph{Normal} and $1,\dots,C$ ($C=13$) denote the AWID3 attack families. In fold $u\in\{1,\dots,C\}$, family $u$ is unseen: the detector is trained and calibrated on separate partitions of $\mathcal{D}^{(u)}=\{(\mathbf{x}_i,y_i): y_i\neq u\}$ with known label set $\mathcal{K}_u=\mathcal{Y}\setminus\{u\}$, then evaluated on held-out frames from $\mathcal{K}_u\cup\{u\}$. It outputs a closed-set label $\hat y(\mathbf{x})\in\mathcal{K}_u$ and a novelty score $S(\mathbf{x})$. A frame is declared \emph{unknown} if $S(\mathbf{x})>\tau$, and an \emph{alarm} is raised if
\begin{equation}
a(\mathbf{x}) = \big[\hat y(\mathbf{x})\neq 0\big]\ \lor\ \big[S(\mathbf{x})>\tau\big].
\label{eq:alarm}
\end{equation}
An unseen attack frame is therefore detected either as a known attack or as novel; it is missed only when classified as \emph{Normal} \emph{and} assigned a novelty score below or equal to $\tau$. The threshold $\tau$ must be selected without frames from family $u$. Repeating this procedure across all $C$ folds yields a leave-one-attack-family-out (LOAFO) evaluation covering every family.

\section{Proposed Method: ZeroSphere}
\label{sec:method}
Fig.~\ref{fig:arch} summarises ZeroSphere. It comprises feature extraction, a hyperspherical encoder trained with synthetic outlier exposure to produce two geometric scores, a tree-ensemble score, and score fusion with the decision rule~\eqref{eq:alarm}.

\subsection{Frame Representation}
AWID3 frames contain 254 Wireshark fields. We exclude potential identifiers and capture-specific fields: MAC/IP addresses, SSIDs, sequence numbers, absolute timestamps, checksums, and payload bytes. We also remove the two received-signal-strength (RSSI) fields from the radiotap and WLAN-radio headers, since RSSI may encode device location in a fixed testbed (Section~\ref{sec:rssi}). The remaining 73 features comprise five groups: 12 radio/PHY attributes (frame length, inter-arrival time, data rate, channel flags, NAV duration), 11 MAC fields (frame-control flags, type/subtype, reason code, beacon interval), 17 upper-layer attributes (IP TTL and protocol, TCP flags and options, UDP, DNS, HTTP, SSH, TLS and EAPOL lengths/types), 22 protocol-presence indicators, and 11 missing-value indicators. Heavy-tailed magnitudes are transformed using $\operatorname{sign}(v)\log(1+|v|)$, missing values are set to $-1$, and features are standardised using training statistics.

\subsection{Hyperspherical Encoder and Geometric Scores}
An encoder $f_\theta:\mathbb{R}^{73}\!\to\!\mathbb{R}^{64}$, with two hidden ReLU layers of 256 and 128 units, maps each frame to $\mathbf{u}=f_\theta(\mathbf{x})/\|f_\theta(\mathbf{x})\|_2$ on the unit hypersphere. Each known class has a learnable prototype $\mathbf{w}_k$, with $\|\mathbf{w}_k\|_2=1$, and training minimises the normalised softmax loss~\cite{wang2017normface}
\begin{equation}
\mathcal{L}=-\log\frac{\exp\!\big(s\cos(\mathbf{u},\mathbf{w}_y)\big)}{\sum_{k}\exp\!\big(s\cos(\mathbf{u},\mathbf{w}_k)\big)},
\end{equation}
with scale $s=16$. To address class imbalance, mini-batches are sampled with class probabilities $p_k\propto n_k^{1/2}$, where $n_k$ denotes the training class size, balancing natural and uniform sampling.

\textbf{Synthetic outlier exposure:} Unseen attacks may share characteristics with known behaviours. To encourage uncertainty between known classes, we generate synthetic feature-space outliers using cross-family mixup~\cite{zhang2018mixup,zhang2023mixoe}. These vectors need not represent physically valid frames. Each synthetic example is $\tilde{\mathbf{x}}=\lambda\mathbf{x}_a+(1-\lambda)\mathbf{x}_b$, where $\mathbf{x}_a$ is drawn from a known attack family $a$, $\mathbf{x}_b$ from another known class $b\neq a$ (possibly \emph{Normal}), and $\lambda\sim\mathcal{U}(0.3,0.7)$. Following outlier exposure~\cite{hendrycks2019oe}, training encourages uniform class probabilities for these examples:
\begin{equation}
\mathcal{L}_{\mathrm{OE}}=-\frac{1}{|\mathcal{K}_u|}\sum_{k\in\mathcal{K}_u}\log p(k\,|\,\tilde{\mathbf{x}}),\qquad \mathcal{L}_{\mathrm{tot}}=\mathcal{L}+\beta\,\mathcal{L}_{\mathrm{OE}},
\label{eq:oe}
\end{equation}
with $\beta=1$ and 256 synthetic examples per batch. No external outlier dataset is required.

\textbf{Geometric scores:} On the unit hypersphere, cosine similarities lie in $[-1,1]$, allowing novelty to be measured at two complementary scales:
\begin{align}
S_{\mathrm{P}}(\mathbf{x}) &= 1-\max_{k\in\mathcal{K}_u}\cos(\mathbf{u},\mathbf{w}_k), \label{eq:sp}\\
S_{\mathrm{N}}(\mathbf{x}) &= 1-\cos\big(\mathbf{u},\mathbf{u}^{\mathcal{B}}_{(\kappa)}\big), \label{eq:sn}
\end{align}
where $\mathbf{u}^{\mathcal{B}}_{(\kappa)}$ is the $\kappa$-th most similar embedding in a memory bank $\mathcal{B}$ of training embeddings. The \emph{global} score $S_{\mathrm{P}}$ measures distance to the nearest class prototype. The \emph{local} score $S_{\mathrm{N}}$ reflects neighbourhood sparsity and accommodates multimodal classes: \emph{Normal}, for example, includes beacons, data frames, and web traffic from multiple stations, which a single prototype may represent inadequately.

\subsection{Ensemble Evidence}
ReLU networks can be overconfident far from their training support~\cite{hein2019relu}. Axis-aligned tree ensembles provide a different inductive bias by partitioning feature space using thresholds on individual features. ZeroSphere therefore includes a class-balanced random forest (RF)~\cite{breiman2001rf} with 200 trees, trained on the same features, and defines its uncertainty score as $S_{\mathrm{T}}(\mathbf{x})=1-\max_{k}\hat p_{\mathrm{RF}}(k\,|\,\mathbf{x})$. The RF also provides the closed-set decision $\hat y(\mathbf{x})=\arg\max_k \hat p_{\mathrm{RF}}(k\,|\,\mathbf{x})$, since it separates \emph{Normal} traffic from known attacks more accurately than the neural classifier in our evaluation (Section~\ref{sec:ablation}).

\subsection{Calibrated Fusion and Decision}
The three scores have different ranges and distributions. Let $z(S)=(S-\mu_{\mathrm{val}})/\sigma_{\mathrm{val}}$ denote standardisation using the mean and standard deviation of $S$ on the \emph{known} validation split. The final score equally weights the standardised geometric and ensemble views:
\begin{equation}
S(\mathbf{x}) = z\big(z(S_{\mathrm{P}})+z(S_{\mathrm{N}})\big) + z(S_{\mathrm{T}}).
\label{eq:fusion}
\end{equation}
The fusion uses fixed weights; no withheld-family samples enter calibration. The default threshold $\tau$ is the 95th percentile of $S$ on known validation frames, corresponding to a nominal 5\% rejection rate. Alternatively, $\tau$ is selected using benign validation frames to target an overall false-alarm rate $\alpha$ under~\eqref{eq:alarm}, when feasible. We report both operating points.

%% file: sec/sec_setup.tex
\section{Experimental Setup}
\label{sec:setup}
\textbf{Data:} AWID3~\cite{chatzoglou2021awid3} contains 13 attack captures recorded in an 802.1X/EAP enterprise testbed. Each capture interleaves benign frames with frames from one attack family. The full CSV release contains 745 files and 36.9\,M frames. To keep the 13-fold, multi-seed evaluation computationally tractable, we use 106 files covering every attack window. These contain 5.22\,M frames, including 0.33\,M malicious frames. We randomly sample 600 benign frames per file and up to 6{,}000 malicious frames per family, uniformly across that family's malicious frames. The resulting pool contains 121{,}455 frames, including 63{,}600 \emph{Normal} frames. Table~\ref{tab:data} lists the families. The pool is split once into class-stratified 60/20/20\% training, validation, and test partitions, shared across all folds.
\input{tab/tab_data}

\textbf{Baselines:} All methods use identical features and splits. \emph{RF-MSP}: ZeroSphere's random forest with maximum-probability confidence. \emph{IForest}~\cite{liu2008iforest}: an isolation forest with 200 trees, trained exclusively on benign frames, representing anomaly-based WIDS. \emph{MLP-MSP}~\cite{hendrycks2017msp}, \emph{MLP-Energy}~\cite{liu2020energy}, \emph{MLP-Maha.}~\cite{lee2018mahalanobis} (tied covariance), and \emph{MLP-$k$NN}~\cite{sun2022knn}: post-hoc scores from an MLP using the same backbone, softmax cross-entropy, and sampling scheme. \emph{Cos-Proto} and \emph{Cos-$k$NN}: the encoder's individual geometric scores $S_{\mathrm{P}}$ and $S_{\mathrm{N}}$.

\textbf{Metrics:} \emph{AUROC} measures how well the novelty score separates unseen-family frames from known test frames. We also evaluate separation from benign frames alone (AUROC$_{\mathrm{N}}$) and known attacks alone (AUROC$_{\mathrm{A}}$). \emph{FPR95} is the fraction of known frames exceeding the threshold required to detect 95\% of unseen frames. At the default threshold, the \emph{zero-day detection rate} (ZDR) is the fraction of unseen frames triggering an alarm under~\eqref{eq:alarm}, while the \emph{false-alarm rate} (FAR) is the fraction of benign test frames triggering one. \emph{Open-F1} is the macro-F1 across the $C$ known classes and an ``unknown'' class. Finally, ZDR@$\alpha$ measures detection when $\tau$ is calibrated on benign validation frames to target a total FAR of $\alpha\in\{5\%,10\%\}$. All metrics are averaged across the 13 folds.

\textbf{Implementation:} Networks are trained using Adam~\cite{kingma2015adam} with learning rate $10^{-3}$, cosine decay, weight decay $10^{-5}$, batch size 512, and 20 epochs. The memory bank contains $|\mathcal{B}|=20{,}000$ training embeddings, with $\kappa=50$. All learned models except IForest use three seeds; we report seed-averaged results and, for AUROC, the standard deviation across seeds. The implementation uses NumPy and scikit-learn on a two-core CPU. Training one ZeroSphere fold takes under 30\,s.

%% file: tab/tab_data.tex
\begin{table}[!t]
\centering
\caption{Frame pool used in the zero-day study (one fold per attack family; L2: 802.11 MAC layer, L3+: network/application layers).}
\label{tab:data}
\setlength{\tabcolsep}{3.2pt}
\footnotesize
\begin{tabular}{@{}llr|llr@{}}
\toprule
Family & Layer & Frames & Family & Layer & Frames\\
\midrule
Deauth & L2 & 6{,}000 & SSH brute force & L3+ & 3{,}340\\
Disas & L2 & 6{,}000 & Botnet & L3+ & 6{,}000\\
(Re)Assoc & L2 & 3{,}483 & Malware & L3+ & 6{,}000\\
Rogue AP & L2 & 963 & SQL injection & L3+ & 983\\
Krack & L2 & 6{,}000 & SSDP amplif. & L3+ & 6{,}000\\
Kr00k & L2 & 6{,}000 & Website spoof. & L3+ & 6{,}000\\
Evil Twin & L2 & 1{,}086 & \emph{Normal} & -- & 63{,}600\\
\bottomrule
\end{tabular}
\end{table}

%% file: sec/sec_results.tex
\section{Results and Discussion}
\label{sec:results}

\input{tab/tab_main}

\subsection{Comparison with Open-Set Baselines}
Table~\ref{tab:main} reports the LOAFO results. Three limitations emerge among the baselines.
(i) \emph{Confidence scores provide weak novelty discrimination:} MLP-MSP and MLP-Energy achieve AUROC values of 0.568 and 0.518, respectively, consistent with confident predictions on unfamiliar inputs~\cite{hein2019relu}.
(ii) \emph{Closed-set accuracy does not guarantee novelty recognition:} RF-MSP separates unseen frames from benign traffic more effectively (AUROC$_{\mathrm{N}}$ 0.868) than from known attacks (AUROC$_{\mathrm{A}}$ 0.764). On average, 17.6\% of unseen frames receive unanimous tree votes, yielding the same zero novelty score as 76\% of known test frames. Detecting 95\% of unseen frames therefore requires rejecting substantial known traffic (FPR95 0.658).
(iii) \emph{Classification errors constrain alarm budgets:} MLP-Maha.\ and MLP-$k$NN achieve AUROC$_{\mathrm{A}}$ values above 0.81, but their classifier mislabels approximately 7\% of benign validation frames as attacks. Their default FAR exceeds 11\%, making a 5\% budget infeasible (``--''). IForest cannot assign attack-family labels and poorly separates unseen from known attacks (AUROC$_{\mathrm{A}}$ 0.515).

ZeroSphere achieves the highest AUROC ($0.859\pm0.002$), AUROC$_{\mathrm{N}}$ (0.890), and open-set F1 (0.842), alongside the lowest FPR95 (0.300) among the compared baselines. At the default threshold, it detects 73.5\% of unseen-family frames, 15.0 percentage points more than RF-MSP, although its FAR is also higher (3.8\% versus 2.9\%). Its RF decision head permits calibration to a 5\% alarm budget. At matched validation budgets, RF-MSP remains competitive: detection is comparable at 5\% (ZeroSphere 0.800 versus RF-MSP 0.802), while RF-MSP leads at 10\% (0.911 versus 0.860). This difference arises mainly from KRACK and Malware (Section~\ref{sec:family}). ZeroSphere's principal advantage is therefore novelty recognition rather than consistently higher attack detection. Identifying unfamiliar traffic may support triage by avoiding potentially misleading known-family labels.

\begin{figure*}[!t]
\centering
\includegraphics[width=\textwidth]{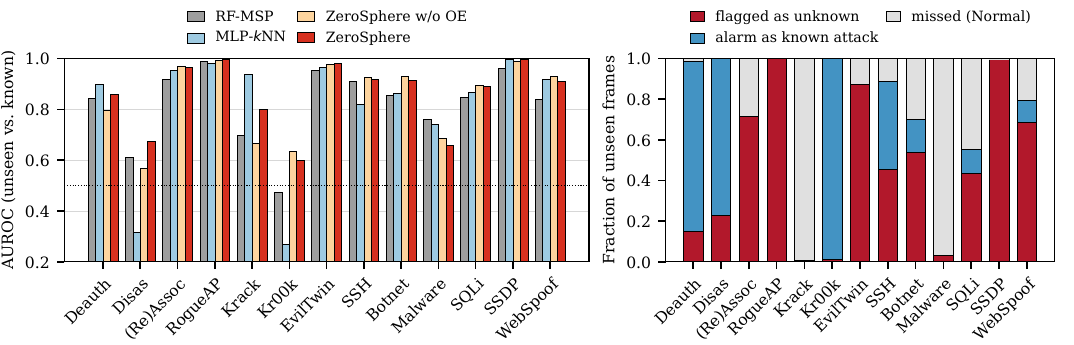}
\caption{Per-family analysis (mean over three seeds). Left: AUROC between frames of the unseen family and known test frames. Right: outcome of the unseen frames under ZeroSphere at the default threshold, i.e., flagged as unknown ($S>\tau$), alarmed as a known attack ($\hat y\neq$ Normal, $S\le\tau$), or missed.}
\label{fig:family}
\end{figure*}

\subsection{Per-Family Analysis}
\label{sec:family}
Fig.~\ref{fig:family} reveals four regimes.
\emph{Structurally novel attacks} (Rogue AP, SSDP amplification, Evil Twin, and (Re)Assoc) exhibit distinctive frame-type or protocol combinations. They achieve AUROC $\geq0.96$, with 72--100\% of frames flagged as unknown.
\emph{Variants of known attacks} (Deauth, Disas, and Kr00k) share deauthentication or disassociation characteristics and achieve AUROC values of 0.60--0.86. Nevertheless, $\geq98.6\%$ of their frames trigger alarms, with known-attack predictions contributing substantially. Thus, frames not recognised as novel can still be detected as related known attacks.
\emph{Application-layer attacks} (SSH, Botnet, SQL injection, and Website spoofing) exhibit intermediate novelty: 55--89\% of their frames are detected, predominantly through unknown flags.
\emph{Stealthy attacks} (KRACK and Malware) remain the most challenging. KRACK manipulates legitimate handshake messages, while Malware frames resemble ordinary traffic, potentially limiting frame-level discrimination. Outlier exposure increases KRACK's AUROC from 0.665 to 0.801, but at least 97\% of frames from both families remain below the default novelty threshold. Cross-entropy MLP distance scores distinguish KRACK more effectively (AUROC 0.97 for Mahalanobis and 0.94 for $k$NN), motivating investigation of additional scoring views. Session-level context, including handshake state and flow statistics, may further improve detection.

\input{tab/tab_ablation}

\subsection{Ablation Study}
\label{sec:ablation}
Table~\ref{tab:ablation} examines individual design choices. The three scores independently achieve AUROC values of 0.814 ($S_{\mathrm{P}}$), 0.792 ($S_{\mathrm{N}}$), and 0.821 ($S_{\mathrm{T}}$). Pairwise combinations reveal trade-offs: the geometric pair achieves FPR95 of 0.299 but FAR of 6.6\%, whereas $S_{\mathrm{P}}+S_{\mathrm{T}}$ yields lower FAR but ZDR of only 0.605. The flat sum of three z-scores achieves comparable AUROC (0.860), but gives greater aggregate weight to the geometric scores. Its FAR increases to 4.7\%, while ZDR@5\% and open-set F1 decrease to 0.781 and 0.835, respectively. View-level standardisation~\eqref{eq:fusion} provides a different balance. Removing synthetic outlier exposure lowers AUROC by 1.6 percentage points and ZDR@5\% by 1.3 points across all three seeds, although default ZDR increases. OE particularly benefits the prototype score, whose AUROC rises from 0.755 to 0.814. Replacing OE with an additive cosine margin~\cite{wang2018cosface} reduces AUROC to 0.810. Using the cosine classification head leaves novelty ranking unchanged but doubles FAR to 7.6\%, making the 5\% budget infeasible and supporting the RF decision head.

\input{tab/tab_rssi}

\subsection{Effect of RSSI Features}
\label{sec:rssi}
Table~\ref{tab:rssi} repeats the evaluation with both RSSI fields restored. Closed-set macro-F1 increases from 0.916 to 0.992, approaching previously reported AWID3 scores, while AUROC improves by approximately 0.07--0.09. However, ZDR@5\% decreases from 0.802 to 0.782 for ZeroSphere and from 0.803 to 0.798 for RF-MSP. RSSI may encode attacker location or device-specific characteristics in this fixed testbed, providing potentially spurious predictive information~\cite{arp2022dos}. The observed gains therefore warrant cross-location validation rather than an assumption of improved generalisation. We recommend reporting AWID3 performance both with and without RSSI features.

\subsection{Complexity and Limitations}
The model has approximately 61.0\,k neural parameters, and its memory bank stores 5.1\,MB of 64-dimensional embeddings. The random forest dominates storage, with $0.98$\,M nodes (164\,MB serialised); depth constraints or boosted trees~\cite{bhutta2024lightgbm} could reduce this footprint. On two CPU cores, batched inference averages approximately 100\,$\mu$s per frame, equivalent to $10^4$ frames/s: 80\,$\mu$s for encoding and $k$-NN search, and 20\,$\mu$s for RF inference. These measurements indicate computational feasibility but do not establish end-to-end deployment performance. Approximate nearest-neighbour search could further reduce computation. Training one fold takes under 30\,s.

This study uses a subset of AWID3 (106 of 745 files) from one testbed. Random frame splitting permits capture-specific dependencies across partitions, and folds share benign traffic. Real deployments may introduce temporal and environmental shifts. Design choices were explored on the same benchmark; fixed fusion weights and known-only threshold calibration do not eliminate selection bias. Independent temporal, capture-level, and cross-dataset evaluations, including earlier AWID data~\cite{kolias2016awid}, remain necessary.

\section{Conclusion}
We formulated IEEE 802.11 intrusion detection as open-set recognition and evaluated a leave-one-attack-family-out protocol on AWID3. ZeroSphere combines a hyperspherical encoder trained with synthetic cross-family outliers, geometric novelty scores, and RF uncertainty, using known traffic for calibration. Across 13 withheld families, it achieves AUROC of 0.859 and reduces RF-MSP's FPR95 from 0.658 to 0.300. Detection at a 5\% validation-calibrated alarm budget is comparable to RF-MSP, indicating that the main benefit lies in novelty recognition. Performance varies substantially across families, with KRACK and Malware remaining challenging. RSSI inclusion improves closed-set scores without improving budget-constrained detection. Future work will investigate session-level context, cross-testbed generalisation, and continual learning after newly encountered families are labelled.

\section*{Acknowledgment}
This work was supported by the Dubai Future Foundation under its Research, Development, and Innovation (RDI) Program, with grant No. 2024UNDUB-ATA-033. The statements made herein are solely the responsibility of the authors.

%% file: tab/tab_main.tex
\begin{table*}[!t]
\centering
\caption{Zero-day detection on AWID3 under the leave-one-attack-family-out protocol (mean over 13 unseen families and, for all learned models except IForest, over three seeds; AUROC $\pm$ std across seeds). Best in bold, second best underlined. ``--'': the closed-set classifier alone already misclassifies more than $\alpha$ of benign validation frames in at least one fold, so the false-alarm budget cannot be met.}
\label{tab:main}
\setlength{\tabcolsep}{4.2pt}
\footnotesize
\begin{tabular}{@{}lccccccccc@{}}
\toprule
& \multicolumn{4}{c}{Threshold-free} & \multicolumn{3}{c}{Default threshold ($\tau$: 95\% of known val.)} & \multicolumn{2}{c}{Fixed alarm budget}\\
\cmidrule(lr){2-5}\cmidrule(lr){6-8}\cmidrule(l){9-10}
Method & AUROC$\uparrow$ & AUROC$_{\mathrm{N}}\uparrow$ & AUROC$_{\mathrm{A}}\uparrow$ & FPR95$\downarrow$ & ZDR$\uparrow$ & FAR$\downarrow$ & Open-F1$\uparrow$ & ZDR@5\%$\uparrow$ & ZDR@10\%$\uparrow$\\
\midrule
\multicolumn{10}{@{}l}{\emph{Anomaly-based}}\\
IForest~\cite{liu2008iforest} & 0.701 & 0.857 & 0.515 & 0.441 & 0.233 & 0.050 & -- & 0.233 & 0.597\\
\multicolumn{10}{@{}l}{\emph{Closed-set confidence}}\\
RF-MSP~\cite{breiman2001rf,hendrycks2017msp} & \underline{0.821{\scriptsize$\pm$0.005}} & \underline{0.868} & 0.764 & 0.658 & 0.585 & \textbf{0.029} & \underline{0.835} & \textbf{0.802} & \textbf{0.911}\\
MLP-MSP~\cite{hendrycks2017msp} & 0.568{\scriptsize$\pm$0.006} & 0.666 & 0.451 & 0.667 & 0.494 & 0.096 & 0.799 & -- & 0.502\\
MLP-Energy~\cite{liu2020energy} & 0.518{\scriptsize$\pm$0.019} & 0.579 & 0.446 & 0.795 & 0.500 & 0.098 & 0.784 & -- & 0.506\\
\multicolumn{10}{@{}l}{\emph{Feature-space distance}}\\
MLP-Maha.~\cite{lee2018mahalanobis} & 0.801{\scriptsize$\pm$0.004} & 0.793 & 0.811 & 0.357 & \textbf{0.819} & 0.113 & 0.789 & -- & 0.803\\
MLP-$k$NN~\cite{sun2022knn} & 0.811{\scriptsize$\pm$0.002} & 0.793 & \textbf{0.832} & \underline{0.338} & \underline{0.792} & 0.121 & 0.782 & -- & 0.718\\
Cos-Proto ($S_{\mathrm{P}}$) & 0.755{\scriptsize$\pm$0.006} & 0.795 & 0.706 & 0.390 & 0.547 & 0.090 & 0.813 & -- & 0.554\\
Cos-$k$NN ($S_{\mathrm{N}}$) & 0.798{\scriptsize$\pm$0.003} & 0.788 & 0.809 & 0.354 & 0.761 & 0.102 & 0.791 & -- & 0.765\\
\midrule
\textbf{ZeroSphere (ours)} & \textbf{0.859{\scriptsize$\pm$0.002}} & \textbf{0.890} & \underline{0.821} & \textbf{0.300} & 0.735 & \underline{0.038} & \textbf{0.842} & \underline{0.800} & \underline{0.860}\\
\bottomrule
\end{tabular}
\end{table*}

%% file: tab/tab_ablation.tex
\begin{table}[!t]
\centering
\caption{Ablation of ZeroSphere (mean over 13 unseen families and three seeds; $^\dagger$seed 0 only). FPR95 and FAR: lower is better.}
\label{tab:ablation}
\setlength{\tabcolsep}{2.4pt}
\footnotesize
\begin{tabular}{@{}lcccccc@{}}
\toprule
Variant & AUROC & FPR95 & ZDR & FAR & O-F1 & ZDR@5\%\\
\midrule
\multicolumn{7}{@{}l}{\emph{Evidences (RF decision)}}\\
$S_{\mathrm{P}}$ only & 0.814 & 0.366 & 0.611 & 0.069 & 0.833 & 0.584\\
$S_{\mathrm{N}}$ only & 0.792 & 0.358 & 0.697 & 0.062 & 0.806 & 0.640\\
$S_{\mathrm{T}}$ only & 0.821 & 0.658 & 0.585 & \textbf{0.029} & 0.835 & \textbf{0.802}\\
$S_{\mathrm{P}}+S_{\mathrm{N}}$ & 0.847 & \underline{0.299} & 0.707 & 0.066 & 0.810 & 0.665\\
$S_{\mathrm{P}}+S_{\mathrm{T}}$ & 0.850 & 0.322 & 0.605 & \underline{0.031} & 0.838 & 0.781\\
$S_{\mathrm{N}}+S_{\mathrm{T}}$ & 0.817 & 0.356 & 0.763 & 0.045 & 0.830 & 0.787\\
flat sum of 3 z-scores & \textbf{0.860} & \textbf{0.297} & \textbf{0.772} & 0.047 & 0.835 & 0.781\\
\textbf{ZeroSphere} (full) & \underline{0.859} & 0.300 & 0.735 & 0.038 & \underline{0.842} & \underline{0.800}\\
\multicolumn{7}{@{}l}{\emph{Training and decision}}\\
w/o outlier exposure & 0.843 & 0.303 & \underline{0.764} & 0.041 & 0.841 & 0.787\\
margin instead of OE$^\dagger$ & 0.810 & 0.349 & 0.750 & 0.046 & \textbf{0.843} & 0.755\\
cosine-head decision & \underline{0.859} & 0.300 & 0.756 & 0.076 & 0.823 & --\\
\bottomrule
\end{tabular}
\end{table}

%% file: tab/tab_rssi.tex
\begin{table}[!t]
\centering
\caption{Effect of the RSSI shortcut (seed 0, 13 folds). K-F1: closed-set macro-F1 on known classes.}
\label{tab:rssi}
\setlength{\tabcolsep}{3.5pt}
\footnotesize
\begin{tabular}{@{}llcccc@{}}
\toprule
Method & RSSI & K-F1$\uparrow$ & AUROC$\uparrow$ & FPR95$\downarrow$ & ZDR@5\%$\uparrow$\\
\midrule
RF-MSP & excluded & 0.916 & 0.824 & 0.658 & 0.803\\
RF-MSP & included & 0.992 & 0.915 & 0.560 & 0.798\\
ZeroSphere & excluded & 0.916 & 0.856 & 0.299 & 0.802\\
ZeroSphere & included & 0.992 & 0.923 & 0.207 & 0.782\\
\bottomrule
\end{tabular}
\end{table}